\documentclass[aps,physrev,twocolumn,groupedaddress]{revtex4-2}

\usepackage{amsmath}
\usepackage{amssymb}
\usepackage{bm}
\usepackage{graphicx}
\usepackage{xcolor}
\usepackage{hyperref}
\usepackage{braket}

\hypersetup{
  colorlinks=true,
  linkcolor=blue,
  citecolor=blue,
  urlcolor=blue
}

\setcitestyle{super,sort&compress}

\newcommand{\epsmat}{\boldsymbol{\varepsilon}}
\newcommand{\chimat}{\boldsymbol{\chi}^{0}}
\newcommand{\Vmat}{\mathbf{V}}
\newcommand{\Kmat}{\mathbf{K}}

\begin{document}

\title{Anomalous plasmon mode shifts induced by varying nonlocal Coulomb interaction}

\author{Yuetian Zhang}
\affiliation{College of Physics and Optoelectronic Engineering, Shenzhen University, Shenzhen 518060, China}
\author{Yunjin Yu}
\affiliation{College of Physics and Optoelectronic Engineering, Shenzhen University, Shenzhen 518060, China}
\author{Zhihao Jiang}
\email{zjiang@szu.edu.cn}
\affiliation{College of Physics and Optoelectronic Engineering, Shenzhen University, Shenzhen 518060, China}

\date{\today}

\begin{abstract}
Plasmons are collective excitations of the electron density whose frequencies depend sensitively on the Coulomb interaction. 
In this work, we establish a unified criterion for determining the direction of plasmon frequency shifts under changes in the Coulomb interaction.
Within the random phase approximation at fixed independent-particle polarizability, the first-order frequency shift of an isolated, lossless plasmon in a real-hopping model has the sign determined by the quadratic form of the Coulomb perturbation evaluated on the mode's induced charge density. 
Uniformly weakening a positive-definite Coulomb interaction or reducing its repulsive on-site terms alone redshifts every such mode, whereas weakening the intersite repulsion can produce an anomalous blueshift.
We show how momentum and the charge distribution within the unit cell determine the shift direction in periodic chains and demonstrate, using a
Fibonacci quasicrystal, that the criterion also applies in complicated real-space structures without translational symmetry.
\end{abstract}

\maketitle

\section{Introduction}\label{sec:introduction}
Plasmons are collective oscillations of the electron density for which the Coulomb interaction provides the restoring force~\cite{BohmPines1951,PinesBohm1952,BohmPines1953,NozieresPines1958}.
Reducing this interaction strength is therefore generally expected to lower the plasmon frequency.
This relation has been explicitly demonstrated in a two-dimensional electron gas, where the long-wavelength plasmon frequency varies inversely with the square root of the background dielectric constant~\cite{Stern1967}.
Consistent with this picture, both calculations and experiments on layered metals show that stronger substrate screening can lower the plasmon frequency~\cite{Jiang2021,Song2021}.
At fixed carrier density and small in-plane wave vector, bringing a metal gate closer to graphene strengthens screening and lowers the plasmon frequency~\cite{Principi2018,AlonsoGonzalez2017,AlcarazIranzo2018}.
Within the crystal, screening by interband transitions can likewise reduce the intraband plasmon energy at finite wave vectors~\cite{Andersen2013,daJornada2020}, contributing to the nearly flat dispersion observed in atomically thin $\mathrm{TaS}_2$~\cite{Do2025}.
These results support the familiar expectation that weakening the effective Coulomb repulsion softens plasmons~\cite{Stern1967,Jiang2021,Song2021,Principi2018,AlonsoGonzalez2017,AlcarazIranzo2018,Andersen2013,daJornada2020,Cudazzo2013,Do2025,Jiang2020,Chen2021,Echarri2020}.

One counter-intuitive question may be asked whether the reversed physical picture can happen, where reduced Coulomb interactions push a plasmon mode to an even higher energy.
The familiar expectation of a redshift follows when the Coulomb interaction is globally scaled down, however, partially modifying the interaction can have a different effect.
For instance, on a real-space lattice of localized density orbitals, the Coulomb matrix contains both on-site (diagonal) repulsion and nonlocal (off-diagonal) intersite interactions extending over different spatial ranges~\cite{Wehling2011,Roesner2015,vanLoon2023}.
It is then less obvious whether every plasmon mode should soften when weakening an individual local or non-local component of the interaction matrix.
One clue comes from a pair of Coulomb-coupled conducting layers~\cite{DasSarma1981}. 
Increasing their separation weakens the interlayer repulsion and, at a fixed in-plane wave vector, raises the energy of the out-of-phase plasmon while lowering that of the in-phase mode~\cite{Hwang2009,IntVeld2026}. 
This example motivates a further investigation of how plasmons in quantum-mechanical microscopic systems respond to selective modifications of the Coulomb interaction.

In this study, we establish a unified criterion for the direction of plasmon frequency shifts under variations in the Coulomb interaction $\Vmat(g)$ tuned by the parameter $g$, no matter whether the tuning is global, on-site, or nonlocal. 
The plasmons are considered within the random phase approximation (RPA), and we focus on well isolated and lossless modes outside the particle-hole continuum~\cite{Khaliji2020}. 
For real-hopping models, we show that for a particular plasmon mode $\omega_\nu$, the direction of its first-order frequency shift responding to Coulomb potential variation is determined via the quadratic form $\langle\rho_\nu|\partial_g\Vmat|\rho_\nu\rangle$, where $\ket{\rho_\nu}$ is the charge density oscillation pattern of the mode. 
Globally weakening a positive-definite Coulomb interaction, or merely reducing its repulsive on-site terms alone, always redshifts each such mode. 
However, when only the nonlocal intersite repulsion is weakened, the sign of the quadratic form is indefinite, depending on the mode’s charge profile.
In this scenario, a blueshift under weakened repulsion can happen, which we refer to as an \emph{anomalous plasmon shift}.
We demonstrate this in several models analytically and numerically.
Even for bulk plasmons in a simple one-dimensional chain, they can exhibit redshift or blueshift under the same reduction in intersite repulsions, depending on their momenta. 
For multiband systems, we start from the Su--Schrieffer--Heeger (SSH) model and map the regions of redshift and blueshift across the phason--momentum plane, and further extend the analysis to commensurate off-diagonal Aubry--Andr\'e--Harper chains. 
Finally, we perform real-space calculations on a Fibonacci quasicrystal, verifying that our theoretical criterion predicts the direction of the plasmon mode shift even in complex structures without translational invariance.

\section{Interaction-controlled plasmon mode shifts}\label{sec:interaction_only_theory}
Interaction-strength scaling~\cite{Bernadotte2013,Mueller2021,Krauter2015,Bryant2016} and measures based on the induced charge and its Coulomb potential~\cite{Bursi2016,Zhang2017} have been used to identify plasmonic excitations in molecules and nanostructures.
To formulate a general criterion for interaction-induced plasmon shift, we consider the dielectric matrix in a localized density basis with tunable Coulomb interactions, which, within the random phase approximation (RPA)~\cite{Jiang2020,Wedel2018,Guan2021}, is given by
\begin{equation}
\epsmat(\omega;g)=\mathbf{I}-\Vmat(g)\chimat(\omega). \label{eq:epsilon_w_g}
\end{equation}
The parameter $g$ only controls the strength of Coulomb interaction matrix elements in $\Vmat(g)$, while leaving the noninteracting polarization matrix $\chimat(\omega)$ unchanged.
The latter is determined by the independent-particle Hamiltonian and equilibrium occupations.

Assuming a simple, well-isolated, lossless plasmon mode at positive frequency $\omega_\nu(g)$ outside the particle--hole continuum, its self-sustained potential pattern is a zero-mode of the dielectric matrix~\cite{Wedel2018,Andersen2012}:
\begin{equation}
\epsmat(\omega_\nu;g)|\phi_\nu\rangle=0. \label{eq:dielectric_zero_mode}
\end{equation}
The corresponding induced charge density oscillation pattern obeys $|\rho_\nu\rangle=\chimat(\omega_\nu)|\phi_\nu\rangle$.
In the lossless frequency window, $\chimat$ is Hermitian, although it need not be invertible and $\epsmat$ need not be Hermitian.
Since $\Vmat$ is Hermitian and $\ket{\phi_\nu} = \Vmat \ket{\rho_\nu}$, we have $\langle\rho_\nu|\epsmat(\omega_\nu;g)=0$.
Differentiating Eq.~\eqref{eq:dielectric_zero_mode} along the isolated mode branch and multiplying by $\bra{\rho_\nu}$ gives
\begin{equation}
\frac{d\omega_\nu}{dg} = \frac{\langle\rho_\nu|\partial_g\Vmat|\rho_\nu\rangle} {\mathcal Z_\nu}, \label{eq:dw_dg}
\end{equation}
with $\mathcal Z_\nu = -\langle\phi_\nu|\partial_\omega\chimat(\omega_\nu)|\phi_\nu\rangle$. 
For $\chimat(\omega)$ locally invertible, the inverse-response formulation gives the equivalent density kernel
\begin{align}
\Kmat(\omega;g) &= [\chimat(\omega)]^{-1}-\Vmat(g), \label{eq:density_kernel}
\end{align}
which is Hermitian at the lossless mode $\omega_\nu$ and whose zero eigenmode $\Kmat(\omega_\nu;g)|\rho_\nu\rangle=0$ produces the charge density oscillation pattern~\cite{Bursi2016}.
The denominator in Eq.~\eqref{eq:dw_dg} is equivalently calculated by $\mathcal Z_\nu=\langle\rho_\nu|\partial_\omega[\chimat]^{-1}|\rho_\nu\rangle$.
For the real-hopping tight-binding models in a real density basis, it can be shown that $\mathcal Z_\nu>0$ (see Appendix~\ref{app:plasmon_shift_criterion}).
Consequently, the sign of $\langle\rho_\nu|\partial_g\Vmat|\rho_\nu\rangle$ entirely determines the local interaction-induced shift.
For a small decrease of $g$, a positive quadratic form produces a redshift and a negative one produces a blueshift.
This is the main theoretical criterion we have derived for determining the direction of plasmon mode shift with varying interaction.

\section{Nonlocal interactions and anomalous mode shifts}\label{sec:nonlocal_nteraction}
We apply Eq.~\eqref{eq:dw_dg} to global, onsite, and nonlocal interaction variations.
All interaction derivatives keep the full $\chimat(\omega)$ fixed and refer to simple, isolated, lossless modes, with $\mathcal Z_\nu>0$ under the assumptions established above.

\paragraph{Global scaling.}
For $\Vmat(g)=g\Vmat_0$ with $g>0$ and $\Vmat_0$ positive definite on the responding density subspace,
\begin{equation}
\frac{d\omega_\nu}{dg} = \frac{\langle\rho_\nu|\Vmat_0|\rho_\nu\rangle}{\mathcal Z_\nu}>0. \label{eq:complete_interaction_monotonicity}
\end{equation}
Thus, weakening the entire interaction redshifts each stable isolated plasmon mode.
For example, increasing the uniform background dielectric constant redshifts the calculated plasmon spectra of SSH chains~\cite{Jiang2020}.

\paragraph{Onsite scaling.}
In a localized real-space density basis, we let the controlling parameter $g$ only scale the on-site part:
\begin{equation}
\Vmat = g\Vmat_{\mathrm{loc}} + \Vmat_{\mathrm{nl}}, \quad (V_{\mathrm{loc}})_{ij}=U_i\delta_{ij},\ U_i>0. \label{eq:interaction_decomposition}
\end{equation}
Then
\begin{equation}
\frac{d\omega_\nu}{dg}
=\frac{\sum_i U_i|\rho_{\nu i}|^2}{\mathcal Z_\nu}>0,
\label{eq:onsite_monotonicity_v2}
\end{equation}
so weakening the repulsive onsite interaction also redshifts every nontrivial mode.
In an SSH chain, unequal on-site repulsions at the two ends were found to split a degenerate pair of edge plasmons~\cite{Jiang2020}.

\paragraph{Nonlocal scaling.}
We now let $g$ scale only the nonlocal part, $\Vmat=\Vmat_{\mathrm{loc}}+g\Vmat_{\mathrm{nl}}$, where $(V_{\mathrm{nl}})_{ij}=(1-\delta_{ij})V_{ij}$.  
Although its individual matrix elements $(V_{\mathrm{nl}})_{i\neq j}>0$ are repulsive, $\Vmat_{\mathrm{nl}}$ is indefinite in the full site space.
The relevant mode-resolved quadratic form is
\begin{align}
\mathcal C_\nu^{\mathrm{nl}} 
= \langle\rho_\nu|\Vmat_{\mathrm{nl}}|\rho_\nu\rangle 
= 2\sum_{i<j}V_{ij}\operatorname{Re}\!\left(\rho_{\nu i}^{*}\rho_{\nu j}\right), \label{eq:nonlocal_charge_correlation}
\end{align}
which gives
\begin{equation}
\frac{d\omega_\nu}{dg} = \frac{\mathcal C_\nu^{\mathrm{nl}}}{\mathcal Z_\nu}. \label{eq:nonlocal_mode_shift}
\end{equation}
For a small nonlocal weakening $\delta g<0$, the first-order shift $\delta\omega_\nu^{(1)} = (d\omega_\nu/dg)\delta g$ obeys
\begin{equation}
\begin{array}{ccl}
\mathcal C_\nu^{\mathrm{nl}}>0
&\Longrightarrow&\delta\omega_\nu^{(1)}<0\quad\text{(redshift)},\\[2pt]
\mathcal C_\nu^{\mathrm{nl}}<0
&\Longrightarrow&\delta\omega_\nu^{(1)}>0\quad\text{(blueshift)},\\[2pt]
\mathcal C_\nu^{\mathrm{nl}}=0
&\Longrightarrow&\delta\omega_\nu^{(1)}=0.
\end{array}
\label{eq:nonlocal_sign_rule}
\end{equation}
We refer to this as {\it anomalous mode shift behavior} to be distinguished from the regular monotonic mode-shift behavior induced by varying global or on-site Coulomb interactions.
Its origin is the relative phase of the induced densities: in-phase and out-of-phase components contribute with opposite signs to the interaction-weighted sum~\cite{Husain2023,Schultz2025}.

Previous studies have found opposite shifts of the in-phase and out-of-phase plasmons in macroscopic two-layer coupled-systems as the interlayer Coulomb interaction was varied~\cite{Hwang2009,IntVeld2026}.
The physical picture is consistent with our present microscopic theory by effectively considering the two-orbital limit in Eq.~\eqref{eq:nonlocal_charge_correlation}.
For the case of two equivalent orbitals, the induced-density modes reduce to the symmetric and antisymmetric combinations, $\rho_1=\rho_2$ and $\rho_1=-\rho_2$, respectively.
For the repulsive inter-orbital interaction $V_{12}$, the former gives $\mathcal{C}^{\rm nl}>0$ while the latter has $\mathcal{C}^{\rm nl}<0$, thereby showing blueshift and redshift upon increasing $V_{12}$.

Our microscopic theory is, however, more general, as Eqs~\eqref{eq:nonlocal_charge_correlation}--\eqref{eq:nonlocal_sign_rule} set a criterion for the response of an arbitrary isolated plasmon mode to non-local interaction perturbations, without an assumption of translational symmetry or a two-component mode classification.
In a general multi-orbital lattice, a simple bonding/anti-bonding picture becomes vague, yet the criterion by summing all non-local interacting pairs weighted by their charge density correlation can still precisely determine the mode shift direction.
Surprisingly, such anomalous mode shift can occur even in a uniform single-orbital chain, which is essentially distinct from the conventional coupled-plasmon systems~\cite{Hwang2009,IntVeld2026,Silveiro2015}.
The criterion also applies to real-space non-periodic systems, such as interfaces, local defects, and quasicrystals.

\section{Model calculations} \label{sec:model_calculation}
\subsection{Momentum-selected anomalous mode shifts in a uniform chain}\label{subsec:uniform_chain}

\begin{figure}[t]
    \centering
    \includegraphics[width=8.6cm]{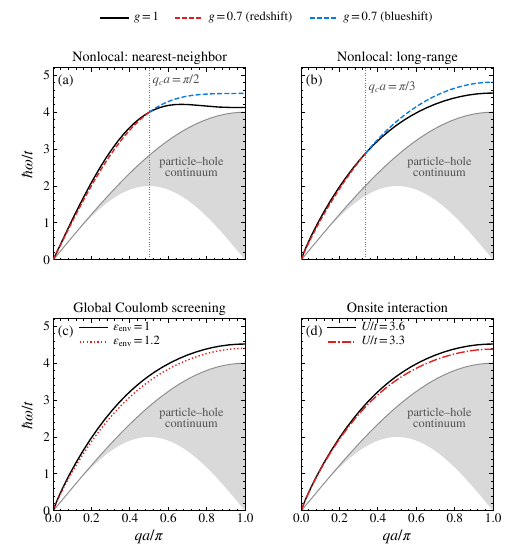}
    \caption{Momentum-selected anomalous plasmon shifts in a half-filled
    uniform chain.
    (a,b) Nonlocal interactions are reduced from $g=1$ (black solid)
    to $g=0.7$ (red dashed for redshifts; blue dashed for blueshifts).
    Vertical dotted lines mark the analytical crossings:
    $q_ca=\pi/2$ for (a) nearest-neighbor interactions and
    $q_ca=\pi/3$ for (b) long-range interactions.
    (c) Global screening,
    $V(q)=[U+V_{\mathrm{nl}}(q)]/\epsilon_{\mathrm{env}}$,
    with $\epsilon_{\mathrm{env}}=1$ (black solid) and $1.2$ (red dotted).
    (d) Onsite interaction reduced from $U/t=3.6$ (black solid)
    to $3.3$ (red dash-dotted).
    Panels (c,d) use the long-range nonlocal interaction.
    Gray regions indicate the particle--hole continuum.
    Parameters: $t=a=\hbar=1$, $\mu=0$, $T=0$, $g_s=2$,
    $U/t=3.6$, and $V_1/t=V_c/t=1.5$, unless varied explicitly.}
    \label{fig:uniform_chain_interaction_shifts}
\end{figure}
We first demonstrate that opposite responses to nonlocal-interaction variations do not require coupled subsystems or multiple orbitals per unit cell.
Consider a periodic chain with one localized orbital at each position $R_j=ja$ and the nearest-neighbor tight-binding Hamiltonian
\begin{equation}
H_0 = -t\sum_j \left(c_j^\dagger c_{j+1}+\mathrm{H.c.}\right). \label{eq:uniform_chain_hamiltonian}
\end{equation}
Spin indices are suppressed.
The interaction is defined in the localized basis as
\begin{equation}
H_{\mathrm C}= \frac{1}{2}\sum_{ij}\delta n_i \left[U\delta_{ij}+g(1-\delta_{ij})V_{ij}\right]\delta n_j, \label{eq:uniform_chain_interaction}
\end{equation}
where $\delta n_i=n_i-\langle n_i\rangle$ is the fluctuation of the total onsite density, and $g$ scales all offsite matrix elements while $H_0$ and the complete $\chi^0$ are held fixed.
For translationally invariant interactions, $V_{i,i+m}=V_m=V_{-m}$, the Fourier transform gives
\begin{equation}
V(q,g) = U + g V_{\mathrm{nl}}(q), \label{eq:uniform_chain_vq}
\end{equation}
where the nonlocal part is $V_{\mathrm{nl}}(q) = 2\sum_{m\geq1} V_m \cos(mqa)$, and $m$ labels the separation $ma$ between lattice sites.
The infinite sum is understood in the thermodynamic limit.
We consider nonzero momenta in the first Brillouin zone, $0<|q|\leq\pi/a$.

For a chain of $N$ sites, the normalized density mode $\rho_{q,j} = e^{iq R_j} / \sqrt{N}$ gives
\begin{equation}
\mathcal C^{\mathrm{nl}}(q) = \langle\rho_{q}|\Vmat_{\mathrm{nl}}|\rho_{q}\rangle = V_{\mathrm{nl}}(q). \label{eq:uniform_chain_Cnl}
\end{equation}
Its sign determines the direction of the interaction-induced frequency shift, so momentum itself selects the response to nonlocal weakening.
For a nearest-neighbor-truncated interaction, $V_m = V_1 \delta_{m1}$ with $V_1>0$,
\begin{equation}
\mathcal C^{\mathrm{nl}}(q) = 2 V_1 \cos(qa). \label{eq:uniform_chain_nn_result}
\end{equation}
The critical momentum is $q_c = \pi/(2a)$: $\mathcal C^{\mathrm{nl}}(q)$ is positive for $0<|q|<q_c$, negative for $q_c<|q|\leq\pi/a$, and zero at $|q|=q_c$.
For the full long-range Coulomb interaction, $V_m = V_c/m$ with $V_c>0$ gives
\begin{equation}
V_{\mathrm{nl}}(q) = -2 V_c \ln\!\left[2\sin\!\left(\frac{|q|a}{2}\right)\right]. \label{eq:uniform_chain_coulomb_result}
\end{equation}
The critical momentum becomes $q_c = \pi/(3a)$.
For either interaction, nonlocal weakening redshifts modes with $|q|<q_c$ and blueshifts those with $|q|>q_c$, provided they remain isolated and outside the particle--hole continuum.
At the respective critical momenta, $V_{\mathrm{nl}}(q_c)=0$ and hence $V(q_c,g)=U$ is independent of $g$.
The plasmon frequency there is therefore exactly unchanged within the fixed-$\chi^0$ model, whenever a lossless pole exists.

To test these sign predictions, we calculate the RPA plasmon dispersions of the half-filled uniform chain at zero temperature, focusing on isolated lossless modes outside the particle--hole continuum.
For all numerical calculations presented in this paper, we use units with $\hbar=1$ and show $\hbar$ explicitly on the energy axes of plots.
The parameters are specified in Fig.~\ref{fig:uniform_chain_interaction_shifts}, and computational methods are given in Appendix~\ref{app:eels}.
For both nearest-neighbor and long-range interactions [Figs.~\ref{fig:uniform_chain_interaction_shifts}(a,b)], reducing the nonlocal interaction from $g=1$ to $g=0.7$ redshifts modes with $|q|<q_c$ and blueshifts those with $|q|>q_c$.
The dispersions cross exactly at the predicted $q_c$.
Global screening of the positive full Coulomb kernel and weakening only the onsite interaction instead redshift all displayed modes [Figs.~\ref{fig:uniform_chain_interaction_shifts}(c,d)].
These results confirm that the momentum-dependent sign of the nonlocal quadratic form controls the shift direction.

\subsection{Phason-controlled anomalous mode shifts in an SSH chain} \label{subsec:ssh_phason_control}

\begin{figure}[t]
  \centering
  \includegraphics[width=\columnwidth]{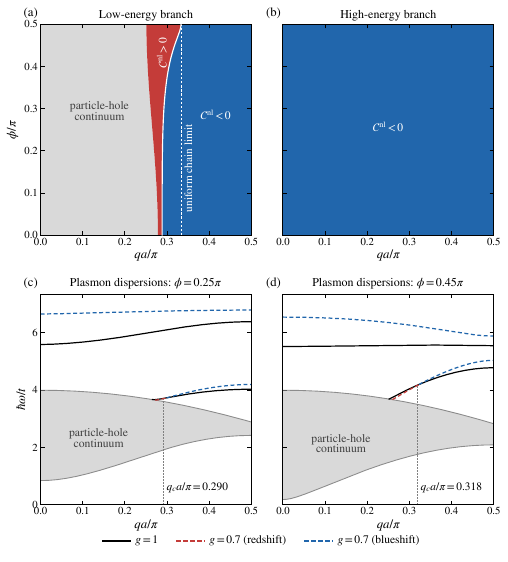}
  \caption{Phason control of plasmon shifts in the half-filled SSH chain.
  (a,b) Sign of $\mathcal C_\nu^{\mathrm{nl}}$ at $g=1$ for the low- and
  high-energy branches, respectively. Red (positive) and blue (negative)
  indicate a local redshift and blueshift, respectively, upon weakening
  the nonlocal interaction. Gray in (a) indicates that no isolated
  low-energy pole lies outside the full particle--hole continuum.
  The white curve marks $\mathcal C_{\rm l}^{\mathrm{nl}}=0$; the
  vertical dashed line marks the uniform-chain value $q_ca=\pi/3$.
  (c,d) Dispersions at $\phi=0.25\pi$ and $0.45\pi$ for $g=1$ (black
  solid) and $g=0.7$ (dashed). Red and blue dashed segments denote finite
  redshifts and blueshifts relative to $g=1$.
  The dotted lines mark the local zeros from (a); gray shading shows
  the particle--hole continuum. Parameters: $t=a=\hbar=1$, $\mu=T=0$,
  $g_s=2$, $U/t=12$, $V_c/t=6$, $\lambda=0.3$, and $V_r=V_c/r$ for
  integer site separations $r\geq1$.}
  \label{fig:ssh_phason_control}
\end{figure}
The uniform chain selects the shift direction through momentum alone.
We now ask how the charge distribution within a unit cell changes this selection. 
Consider a Su--Schrieffer--Heeger (SSH) chain~\cite{Su1979} with two sites $\rm A$ and $\rm B$ in a unit cell.
Its Hamiltonian is
\begin{equation}
H_0 = -\sum_n\left[ t_0(\phi)c_{n{\rm A}}^{\dagger}c_{n{\rm B}} + t_1(\phi)c_{n{\rm B}}^{\dagger}c_{n+1,{\rm A}} + \mathrm{H.c.}\right]. \label{eq:ssh_hamiltonian}
\end{equation}
The phason $\phi$ tunes the intracell and intercell hoppings,
\begin{equation}
t_0(\phi)=t(1+\lambda\cos\phi),\ t_1(\phi)=t(1-\lambda\cos\phi), \label{eq:ssh_hoppings}
\end{equation}
where $t$ is the mean hopping.
The lattice sites are equally spaced, with $R_{n{\rm A}}=2na,\,R_{n{\rm B}}=(2n+1)a$, so varying $\phi$ changes $\boldsymbol\chi^0_\phi$ but leaves the Coulomb matrix unchanged. 
The uniform chain is recovered at $\phi=\pi/2$.

We investigate plasmon frequency shift in the SSH model over the phason-momentum ($\phi$-$q$) space.
At each fixed $\phi$, we vary only the nonlocal interaction strength $g$.
Equation~\eqref{eq:nonlocal_mode_shift} then relates the sign of $\mathcal C_\nu^{\mathrm{nl}}$ to the shift direction of an isolated plasmon.
Only excitations outside the particle--hole continuum are considered. 
Numerical results are summarized in Fig.~\ref{fig:ssh_phason_control}.

Within its lossless domain, the low-energy branch responds to an infinitesimal decrease in $g$ by redshifting below $q_c(\phi)$ and blueshifting above it [Fig.~\ref{fig:ssh_phason_control}(a)]. 
The boundary approaches the uniform chain result of $q_ca=\pi/3$ as $\phi\to\pi/2$. 
The high-energy branch blueshifts throughout the domain shown in Fig.~\ref{fig:ssh_phason_control}(b).
The dispersions in Fig.~\ref{fig:ssh_phason_control}(c,d) show the corresponding finite shifts. 
At $\phi=0.25\pi$ and $0.45\pi$, the local zeros at $g=1$ are $q_ca/\pi=0.290$ and $0.318$, respectively.
These zeros describe the initial slope with respect to $g$. 
For the finite change from $g=1$ to $0.7$, the low-energy dispersions instead cross at $qa/\pi=0.299$ and $0.323$, respectively.

To understand the mode shift criterion in the SSH model, we consider an arbitrary plasmon mode (lossless, isolated and non-degenerate) on branch $\nu$ at fixed $q$~\footnote{For all plasmon calculations in the paper, we consider modes with nonzero $q$.} and $\phi$.
The density kernel at $\omega_\nu$ is Hermitian and has equal diagonal elements due to sublattice equivalence:
\begin{equation}
\Kmat(q,\omega_\nu) = \begin{pmatrix} K_{\rm d} & K_{\rm AB}\\ K_{\rm AB}^* & K_{\rm d} \end{pmatrix}. \label{eq:ssh_density_kernel_form}
\end{equation}
At a simple zero, its normalized null vector gives equal charge magnitudes on $\rm A$ and $\rm B$ with a phase difference between two sublattices, which can be expressed as 
\begin{equation}
|\rho_\nu\rangle = \frac{1}{\sqrt{2}} \begin{pmatrix}1\\ e^{i\theta_\nu}\end{pmatrix},\ \theta_\nu=\arg(\rho_{\nu {\rm B}}/\rho_{\nu {\rm A}}). \label{eq:ssh_density_textures}
\end{equation}
In the same sublattice basis, letting $x=qa$, the nonlocal Coulomb interaction has the form
\begin{equation}
\mathbf V_{\mathrm{nl}}(q)= 
\begin{pmatrix}
    D_q & B_qe^{-i x}\\
    B_qe^{i x} & D_q
\end{pmatrix}, \label{eq:ssh_vnl_site}
\end{equation}
with
\begin{align}
D_q &= 2\sum_{m=1}^{\infty}V_{2m}\cos(2mx), \label{eq:ssh_D_fourier} \\
B_q &= 2\sum_{m=0}^{\infty}V_{2m+1}\cos[(2m+1)x], \label{eq:ssh_B_fourier}
\end{align}
determined by discrete Fourier summations excluding on-site interaction terms.
Finally, its expectation value in Eq.~\eqref{eq:ssh_density_textures} is therefore
\begin{equation}
\mathcal C_\nu^{\mathrm{nl}} = \langle\rho_\nu|\mathbf V_{\mathrm{nl}}(q)|\rho_\nu\rangle
= D_q+B_q\cos(\theta_\nu-x), \label{eq:ssh_Cnl_phase}
\end{equation}
whose sign determines the shift direction for the plasmon mode $\omega_\nu$.

Eq.~\eqref{eq:ssh_Cnl_phase} shows that the intracell relative phase $\theta_\nu$ of the charge density distribution alone does not directly imply the mode shift direction.
Empirical picture that associates bonding types to mode shift directions is not rigorous. 
The bonding-like or antibonding-like character of a mode specifies only the sign of $\cos\theta_\nu$, whereas the shift depends on the full combination $D_q+B_q\cos(\theta_\nu-x)$.
Coulomb interaction channels play an important role here.

For the long-range Coulomb interaction $V_r=V_c/r$ used in Fig.~\ref{fig:ssh_phason_control}, we get, for $0<x\leq\pi/2$, $D_q= -V_c \ln(2\sin x), B_q = V_c\ln\!\cot\frac{x}{2}$.
The shift criterion for either branch reads
\begin{equation}
\frac{\mathcal C_\nu^{\mathrm{nl}}}{V_c} = -\ln(2\sin x) + \ln\!\left[\cot(x/2)\right]\cos(\theta_\nu-x). \label{eq:ssh_Cnl_coulomb}
\end{equation}
At the reduced-zone boundary ($x=\pi/2$), $B_q=0$ and $\mathcal C_\nu^{\mathrm{nl}}=-V_c\ln 2<0$; thus, weakening the nonlocal interaction blueshifts any isolated mode there, irrespective of its intracell phase. 
Away from the boundary, varying $\phi$ can change $\theta_\nu$ while leaving $D_q$ and $B_q$ fixed. 
This is how the phason tunes the momentum at which the two terms cancel, and then reverse the sign of shift.
At $q=0$, charge conservation requires $\rho_A+\rho_B=0$ for a finite-frequency mode, so the upper branch starts with an exactly out-of-phase charge oscillation. 
At finite $q$, the calculated upper branch remains antibonding-like in our cell convention. 
For $0<x\leq\pi/3$, its relative phase gives $D_q+B_q\cos(\theta_{\rm h}-x)<0$. 
For $\pi/3<x\leq\pi/2$, the sign is independent of the mode: since $B_q\geq0$, even the upper bound $D_q+B_q=-2V_c\ln[2\sin(x/2)]$ is negative. 
Thus weakening the nonlocal interaction blueshifts the upper branch throughout Fig.~\ref{fig:ssh_phason_control}(b). 

\subsection{Channel decomposition for the mode-shift criterion in commensurate AAH chains} \label{subsec:aah_phason}
We extend the discussion for the SSH model to a larger cell by considering a commensurate Aubry--Andr\'e--Harper (AAH) model~\cite{Ganeshan2013} with $M$ sublattices per unit cell,
\begin{align}
H_0(\phi) &= -\sum_j t_j(\phi) \left(c_j^\dagger c_{j+1}+\mathrm{H.c.}\right), \label{eq:aah_model} \\
t_j(\phi) &= t\left[1+\lambda\cos(2\pi j/M+\phi)\right].
\end{align}
The sites are identical and equally spaced at $R_j=ja$.
The hopping modulation periodicity is $L=Ma$, whereas the distance-dependent interaction is invariant under translation by a single spacing $a$. 
This difference in periodicity gives the channel decomposition below. 

At reduced momentum $-\pi/L \leq q < \pi/L$, the normalized charge pattern of an isolated lossless plasmon $\omega_\nu$ has the form
\begin{equation}
\rho_{\nu,ns}=\frac{e^{iqnL}}{\sqrt{N_c}}\,\rho_{\nu s}, \quad \sum_s|\rho_{\nu s}|^2=1, \label{eq:aah_density_bloch}
\end{equation}
where $n$ denotes the unit cell and $s=0,\ldots,M-1$ denote intracell sublattice sites.
$N_c$ is the number of cells. 
For an interaction $V_d$ between sites separated by $da$, we set $V_d=0$ at $d=0$ to exclude the onsite term.
In the thermodynamic limit, matrix elements of the non-local interaction $\mathbf V_{\mathrm{nl}}^{(M)}(q)$ in this cell convention are given by
\begin{equation}
\bigl[\mathbf V_{\mathrm{nl}}^{(M)}(q)\bigr]_{ss'} = \sum_{r\in\mathbb Z} V_{|Mr+s'-s|}\,e^{iqrL}. \label{eq:aah_toeplitz_interaction}
\end{equation}
Its diagonal still includes interactions between sites on the same sublattice in different cells.

To diagonalize this matrix, we consider a plane wave $e^{iQpa}, p=Mn+s$ on the site lattice. 
This plane wave is an eigenstate of the interaction matrix with the eigenvalue
\begin{equation}
V_{\mathrm{nl}}(Q) = 2\sum_{d=1}^{\infty}V_d\cos(Qda). \label{eq:aah_interaction_eigenvalues}
\end{equation}
At fixed $q$, precisely $M$ such waves have the required phase $e^{iqL}$ across a cell. 
Their momenta and normalized intracell vectors are
\begin{align}
Q_l &= q+lG_M, \ G_M = 2\pi/L, \\
[u_l]_s &= \frac{e^{iQ_lsa}}{\sqrt M},\ l=0,\ldots,M-1.
\label{eq:aah_channel_basis}
\end{align}
These vectors form an orthonormal basis for the interaction; a plasmon of the modulated chain can occupy several of these channels.
The weight of mode $\nu$ in channel $l$ is
\begin{equation}
w_{\nu l} = \left|\frac{1}{\sqrt M}\sum_s e^{-iQ_lsa}\rho_{\nu s}\right|^2, \quad \sum_l w_{\nu l}=1. \label{eq:aah_channel_weights}
\end{equation}
Finally, the mode shift coefficient is 
\begin{equation}
\mathcal C_\nu^{\mathrm{nl}}(q,\phi)
=\langle\rho_\nu|\mathbf V_{\mathrm{nl}}^{(M)}(q)|\rho_\nu\rangle = \sum_{l=0}^{M-1} w_{\nu l}\,V_{\mathrm{nl}}(Q_l). \label{eq:aah_weighted_criterion}
\end{equation}

Eq.~\eqref{eq:aah_weighted_criterion} provides a clear physical interpretation: the phason changes the weight distribution $w_{\nu l}$ for a plasmon mode $\nu$ in each interaction channel $l$ while leaving all channel eigenvalues unchanged.
Thus, if every channel with nonzero weight has a positive eigenvalue, a small decrease in $g$ redshifts the mode; if all are negative, it blueshifts.
When both signs contribute, their competition determines the mode shift direction and may induce a sign reversal. 
For $M=2$, the SSH charge vector $(1,e^{i\theta_\nu})/\sqrt{2}$ gives $w_{\nu0}-w_{\nu1}=\cos(\theta_\nu-qa)$. 
The channel eigenvalues are $D_q+B_q$ and $D_q-B_q$, recovering $\mathcal C_\nu^{\mathrm{nl}}=D_q+B_q\cos(\theta_\nu-qa)$ discussed in Sec.~\ref{subsec:ssh_phason_control}.

\subsection{Opposite mode shifts in an open Fibonacci chain} \label{subsec:fibonacci_real_space}

\begin{figure}[t]
  \centering
  \includegraphics[width=\columnwidth]{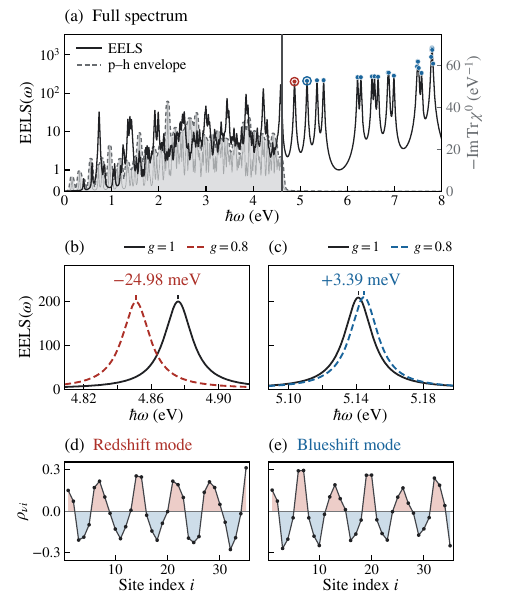}
  \caption{Opposite plasmon shifts in the open Fibonacci chain.
  (a) $\mathrm{EELS}(\omega)=-\mathrm{Im}\,\mathrm{Tr}\,\boldsymbol{\varepsilon}^{-1}(\omega;g)$ at $g=1$ (black, left axis)
  and bare spectrum $-\mathrm{Im}\,\mathrm{Tr}\,\boldsymbol{\chi}^0$
  (gray, right axis; dashed envelope). The vertical line marks the
  highest bare transition energy. Above it, red and blue dots mark
  poles predicted to redshift and blueshift, respectively, for a small
  decrease in $g$; open circles identify the selected pair.
  (b,c) Enlarged windows of the EELS at $g=1$ (solid) and $g=0.8$
  (dashed). (d,e) Corresponding normalized site charges at $g=1$.
  Parameters are $t_A=1.25~\mathrm{eV}$, $t_B=1.00~\mathrm{eV}$,
  $U_0=17.38~\mathrm{eV}$, and $V_1=7.20~\mathrm{eV}$
  (spacing $a=2~\text{\AA}$, background permittivity
  $\varepsilon_{\mathrm b}=1$). At half filling, $T=0$, $\mu=0$,
  and $g_s=2$; the zero-energy orbital has occupation $1/2$ per spin.
  All spectra use an energy broadening of $0.01~\mathrm{eV}$.}
  \label{fig:fibonacci_real_space_shifts}
\end{figure}
The mode shift criterion remains applicable in real-space systems without translational invariance, where the plasmon modes cannot be labeled by a Bloch momentum. 
To demonstrate this, we consider an open chain of off-diagonal Fibonacci quasicrystal.
The chain has equally spaced sites with zero onsite energies and two hopping amplitudes modulated as a Fibonacci series, whose Hamiltonian is given by
\begin{equation}
H_0=\sum_{i=1}^{N-1}t_i \left(c_i^\dagger c_{i+1}+\mathrm{H.c.}\right), \quad t_i\in\{t_A,t_B\}. \label{eq:fibonacci_hamiltonian}
\end{equation}
The Fibonacci bond sequence starts from $S_0=B$ and $S_1=A$, with $S_n=S_{n-1}S_{n-2}$ denoting concatenation~\cite{Jagannathan2021}. 
Only the hoppings follow Fibonacci order. 
Every distinct pair of sites interacts through $V_{ij}(g)=gV_1/|i-j|$, where $V_1$ is the reference nearest-neighbor Coulomb energy. 
Varying $g$ leaves the onsite repulsion $U_0$ and the bare response $\boldsymbol{\chi}^0$ fixed.

For numerical calculation, we take the complete $S_8$ sequence of 34 bonds connecting 35 sites with open ends and evaluate EELS using the real-space RPA method (see Appendix~\ref{app:eels})~\cite{Jiang2020,Wang2015,Westerhout2018}.
Figure~\ref{fig:fibonacci_real_space_shifts}(a) compares the loss spectrum with the discrete particle--hole spectrum of the finite chain.
We focus on modes above the largest bare transition energy, where decay into a single particle--hole pair is kinematically forbidden.
We track all modes above this edge at $g=1$, and determine the sign of their mode shifts under nonlocal interaction weakening.
Only the lowest plasmon mode at $\omega=4.876~\mathrm{eV}$, is predicted to redshift; all other modes are predicted to blueshift, including the neighboring higher-energy mode at $5.141~\mathrm{eV}$. 
To verify the two opposite predictions, we reduce $g$ from $1$ to $0.8$ and compare their peak shifts in the loss spectrum.
Their frequency changes are $-24.98$ and $+3.39~\mathrm{meV}$, respectively [Figs.~\ref{fig:fibonacci_real_space_shifts}(b) and
\ref{fig:fibonacci_real_space_shifts}(c)], in agreement with predictions from the sign criterion formula.
Each mode is faithfully tracked by monitoring the overlap of its normalized charge density vector between successive values of $g$.
Both modes remain isolated and above the particle-hole continuum during the variation of $g$.

The two modes are close in energy, and their normalized charge profiles have comparable peak amplitudes and oscillate on similar length scales along the chain, as shown in Figs.~\ref{fig:fibonacci_real_space_shifts}(d,e).
Visual inspection gives no clear intuition of which mode will redshift or blueshift when the nonlocal interaction is weakened. 
Nevertheless, our general sign criterion of $\mathcal C_\nu^{\mathrm{nl}}=\langle\rho_\nu|\mathbf V_{\mathrm{nl}}|\rho_\nu\rangle$ can still make precise predictions, by accounting for the interaction-weighted charge correlations between all pairs of sites.
The sign is positive for the lower-energy mode and negative for its neighbor higher-energy mode, leading to the opposite shifts observed in Figs.~\ref{fig:fibonacci_real_space_shifts}(b,c).

\section{Conclusion}
In conclusion, our study reveals how the spatial pattern of a plasmon's induced charge and the Coulomb matrix elements being varied together determine the direction of its frequency shift. 
For real-hopping models, within the random phase approximation at fixed independent-particle polarizability, the first-order shift of an isolated, lossless plasmon mode has the sign of the quadratic form of the Coulomb perturbation evaluated on the mode's induced charge density.
Uniformly weakening a positive-definite Coulomb interaction or reducing its repulsive on-site terms alone redshifts every such mode, whereas weakening the intersite repulsion can produce an anomalous blueshift.
In a uniform chain, the same reduction in intersite repulsion redshifts bulk plasmons below a critical momentum and blueshifts them above it, with the crossover set by the spatial range of the interaction.
In the Su--Schrieffer--Heeger chain, the phason tunes the sign reversal boundary for the lower branch, while the upper branch blueshifts throughout the lossless region studied. 
In commensurate off-diagonal Aubry--Andr\'e--Harper chains, the phason redistributes the mode's charge weight among Coulomb interaction channels, whose weighted contributions determine the shift direction. 
Finally, real-space calculations on an open Fibonacci chain confirm the predicted opposite shifts of two neighboring plasmon resonances, demonstrating that the criterion also applies in the absence of translational symmetry.

\section*{Acknowledgments}
This work is supported by the National Natural Science Foundation of China (Grant No. 12604248).

%% *******************************
% Appendix
%% *******************************
\appendix
\section{Derivation of the plasmon shift criterion} \label{app:plasmon_shift_criterion}
Here we provide a detailed derivation for the plasmon shift criterion in Eq.~\eqref{eq:dw_dg} presented in the main text.
For an isolated, lossless plasmon mode $\omega_\nu$, we denote the corresponding dielectric function and polarization function as $\epsmat_\nu=\epsmat(\omega_\nu;g)$ and  $\chimat_\nu=\chimat(\omega_\nu)$.
Both $\chimat_\nu$ and $\Vmat$ are Hermitian matrices.
The relations $|\rho_\nu\rangle=\chimat_\nu|\phi_\nu\rangle$ and $|\phi_\nu\rangle=\Vmat|\rho_\nu\rangle$ therefore give
\begin{equation}
\langle\rho_\nu|\epsmat_\nu = \langle\rho_\nu|-\langle\phi_\nu|\chimat_\nu=0 .
\end{equation}
We consider a total derivative along the mode branch with respect to $g$.
Since $g$ enters only through $\Vmat$, differentiating Eq.~\eqref{eq:dielectric_zero_mode} gives
\begin{equation}
\epsmat_\nu \frac{d|\phi_\nu\rangle}{dg} - (\partial_g\Vmat)|\rho_\nu\rangle - \frac{d\omega_\nu}{dg}\Vmat(\partial_\omega\chimat)_\nu |\phi_\nu\rangle=0 .
\end{equation}
Multiplying by $\langle\rho_\nu|$ eliminates the first term. 
Using $\langle\rho_\nu|\Vmat=\langle\phi_\nu|$ in the last term yields
Eq.~\eqref{eq:dw_dg},
\begin{align}
\frac{d\omega_\nu}{dg} &= \frac{\langle\rho_\nu|\partial_g\Vmat|\rho_\nu\rangle}{\mathcal Z_\nu},\ \mathcal Z_\nu = -\langle\phi_\nu|(\partial_\omega\chimat)_\nu|\phi_\nu\rangle .
\end{align}

In the site basis, the retarded independent-particle susceptibility has the Lehmann representation~\cite{Jiang2020} ($\hbar=1$)
\begin{equation}
\chi^0_{ab}(\omega)=\sum_{i,j} \frac{(f_i-f_j)\langle i|\hat n_a|j\rangle\langle j|\hat n_b|i\rangle}{\omega+E_i-E_j+i0^+},
\end{equation}
where $a,b$ label local orbitals and $i,j$ label single-particle eigenstates with energies $E_i,E_j$ and equilibrium occupations $f_i,f_j$. 
The state sum includes spin. 
Within each spin sector, the transition density on orbital $a$ is $d_{ij,a}\equiv\langle i|\hat n_a|j\rangle = \psi_i^*(a)\psi_j(a)$, where $\psi_i(a)=\langle a|i\rangle$.

For real hoppings in a real orbital basis, the eigenfunctions can be chosen real, so $d_{ij,a}=d_{ji,a}$. 
The transitions $(i,j)$ and $(j,i)$ therefore have the same outer product $|d_{ij}\rangle\langle d_{ij}|$ and opposite occupation differences.
For $E_j>E_i$, we denote $\Delta_{ij}=E_j-E_i$ and $F_{ij}=f_i-f_j\geq0$.
Away from the particle--hole continuum, the two coefficients combine as
\[
  F_{ij}\!\left(\frac{1}{\omega-\Delta_{ij}}
               -\frac{1}{\omega+\Delta_{ij}}\right)
  =\frac{2F_{ij}\Delta_{ij}}{\omega^2-\Delta_{ij}^2}.
\]
Summing once over each pair gives
\begin{equation}
\chimat(\omega)= \sum_{E_j>E_i} \frac{2F_{ij}\Delta_{ij}}{\omega^2-\Delta_{ij}^2} |d_{ij}\rangle\langle d_{ij}|.
\end{equation}
Differentiating with respect to $\omega$ and evaluating at $\omega_\nu$ give
\begin{equation}
\mathcal Z_\nu=4\omega_\nu\sum_{E_j>E_i} \frac{F_{ij}\Delta_{ij}\,|\langle d_{ij}|\phi_\nu\rangle|^2}{(\omega_\nu^2-\Delta_{ij}^2)^2}.
\end{equation}
Every term is nonnegative for $\omega_\nu>0$, giving $\mathcal Z_\nu \geq 0$. 
If the sum vanished, $|\phi_\nu\rangle$ would be orthogonal to every transition with $F_{ij}>0$. 
The spectral representation would then give $|\rho_\nu\rangle=\chimat_\nu|\phi_\nu\rangle=0$, and hence $|\phi_\nu\rangle=\Vmat|\rho_\nu\rangle=0$. 
Thus $\mathcal Z_\nu>0$ for every nontrivial mode under these assumptions.

\section{Identification of plasmons from calculated EELS} \label{app:eels}
We present the method we used to calculate plasmon excitations from the electron energy loss spectrum (EELS) within the random phase approximation (RPA).
Similar methods have been introduced and applied in many previous works, in both the momentum space and the real space~\cite{Andersen2012,Andersen2013,
Cudazzo2013,Wang2015,Westerhout2018,Lewandowski2019,Jiang2020,Jiang2021Basis,Schloemer2021,Papaj2023,Vermilyea2026}.

\paragraph{Independent-particle susceptibility.}
For a periodic system, let $E_{i,k}$ and $f_{i,k}$ denote the energy and occupation of band $i$ at wave vector $k$, and let $u_{ai}(k)$ denote the eigenstate amplitude on orbital $a$ in the unit cell. 
In the internal orbital basis, the matrix elements of non-interacting charge susceptibility are
\begin{equation}
 \begin{split}
 &\chi^0_{ab}(q,\omega)=\frac{g_s}{N_k}\sum_{k,i,j}
 \frac{f_{j,k+q}-f_{i,k}}{E_{j,k+q}-E_{i,k}-\omega-i\eta}\\
 &\qquad\times u_{ai}^{*}(k)u_{aj}(k+q)\,
               u_{bj}^{*}(k+q)u_{bi}(k),
 \end{split}
 \label{eq:eels_chi_periodic}
\end{equation}
where $N_k$ is the number of $k$-points in the Brillouin-zone sum, $g_s$ accounts for spin degeneracy when spin is omitted from the band index, and $\eta>0$ is the broadening.

For a finite system, $a,b$ run over all real-space orbitals. 
From the single-particle eigenstates $\psi_i(a)=\langle a|i\rangle$, we form the transition densities $d_{ij,a}=\psi_i^*(a)\psi_j(a)$ and calculate
\begin{equation}
\chi^0_{ab}(\omega)=g_s\sum_{i,j}\frac{(f_i-f_j)\,d_{ij,a}d_{ij,b}^*}{\omega+E_i-E_j+i\eta}. \label{eq:eels_chi_real}
\end{equation}

\paragraph{Full and mode-resolved loss spectra.}
In either representation we construct the RPA dielectric matrix $\epsmat=\mathbf I-\Vmat\chimat$, using the Coulomb matrix in the same orbital basis. 
For periodic systems this product is evaluated at each $q$. 
Suppressing $q$ below, we define the calculated EELS by the trace over orbitals~\cite{Papaj2023,Vermilyea2026},
\begin{equation}
\mathrm{EELS}(\omega)=-\operatorname{Im}\operatorname{Tr} \big[\epsmat^{-1}(\omega)\big]. \label{eq:eels_trace}
\end{equation}

The dielectric matrix $\epsmat$ has the dimensionality determined by the number of internal orbitals in a unit cell of a periodic system or by the number of all real-space density orbitals in a fully real-space treatment.
To obtain mode-resolved spectra, we denote $\lambda_n(\omega)$ as the $n$-th eigenvalue of $\epsmat(\omega)$.
The mode-resolved spectrum associated with $\lambda_n(\omega)$ is determined by~\cite{Jiang2020,Andersen2012} 
\begin{equation}
\mathrm{EELS}_n(\omega)=-\operatorname{Im}\frac{1}{\lambda_n(\omega)}. \label{eq:eels_mode_resolved}
\end{equation}
The mode-resolved spectrum is particularly useful when tracking a specific plasmon branch, for example, the higher-energy branch or the lower-energy branch in the SSH model.
The full spectrum is the sum of the mode-resolved spectra
\begin{equation}
\mathrm{EELS}(\omega)=\sum_n\mathrm{EELS}_n(\omega). \label{eq:eels_channels}
\end{equation}
A peak in the full spectrum locates a candidate resonance. 
The mode-resolved spectra show which dielectric eigenchannel contributes to that peak.

\paragraph{Particle--hole continuum and isolated plasmons.}
We determine the bare particle--hole spectrum from the anti-Hermitian part of the retarded susceptibility,
\begin{align}
\mathcal A_{\rm ph}(\omega) &=-\frac{\chimat(\omega)-\chimat(\omega)^\dagger}{2i}, \nonumber \\
S_{\rm ph}(\omega) &=\operatorname{Tr}\mathcal A_{\rm ph}(\omega) = -\operatorname{Im}\operatorname{Tr}\chimat(\omega). \label{eq:eels_ph_spectrum}
\end{align}
In the limit $\eta\to0^+$, $\mathcal A_{\rm ph}$ is positive semidefinite at positive frequency. 
Its trace therefore detects particle--hole weight in any orbital density channel. 
For periodic systems, Eq.~\eqref{eq:eels_chi_periodic} gives
\begin{equation}
 \begin{split}
 &S_{\rm ph}(q,\omega)=\frac{\pi g_s}{N_k}\sum_{k,i,j}
   (f_{i,k}-f_{j,k+q})\\
 &\times\delta(\omega+E_{i,k}-E_{j,k+q})
   \sum_a |u_{ai}(k)|^2 |u_{aj}(k+q)|^2 .
 \end{split}
 \label{eq:eels_ph_weight}
\end{equation}
At fixed $q$, the continuum spans the positive transition energies $E_{j,k+q}-E_{i,k}$ for which $f_{i,k}>f_{j,k+q}$ and both states have nonzero amplitude on at least one common orbital. 
Taking these energies over the Brillouin zone gives the continuum edges in the limit $\eta\to0^+$. 
In a finite system the same construction gives discrete lines at $E_j-E_i$ with weights proportional to $(f_i-f_j)\sum_a|d_{ij,a}|^2$.

For an isolated lossless plasmon, the peak lies outside the bare particle--hole continuum and its dielectric eigenvalue satisfies $\lambda_\nu(\omega_\nu)=0$ as $\eta\to0^+$. 
The corresponding right eigenvector gives the mode potential $|\phi_\nu\rangle$. 
Its induced density $|\rho_\nu\rangle=\chimat(\omega_\nu)|\phi_\nu\rangle$ is the charge profile entering the shift criterion in Eq.~\eqref{eq:dw_dg}.

% \bibliography{references}


\end{document}